\documentclass[11pt]{article}
\usepackage[utf8]{inputenc}
\usepackage[T1]{fontenc}
\usepackage[sc]{mathpazo}
\usepackage{microtype}
\usepackage{amsmath,xcolor}
\usepackage{amssymb}
\usepackage{amsthm}
\usepackage{bm,float}
\usepackage{dsfont}
\usepackage{fullpage,caption,wrapfig}
\usepackage{comment}
\usepackage{mathtools}
\usepackage[shortlabels]{enumitem}
\usepackage[backend=bibtex, style=alphabetic, backref=true,maxbibnames=99, url=false]{biblatex} 
\usepackage{bbm}
\usepackage[textsize=small]{todonotes}

\usepackage{nag,tikz}
\usetikzlibrary{calc}
\usetikzlibrary{decorations.pathreplacing, calligraphy}
\usetikzlibrary{shapes, patterns, decorations, fit, intersections, arrows, automata, positioning}

\usepackage[ruled, vlined]{algorithm2e}
\usepackage{multicol}
\usepackage[scaled]{helvet} 
\usepackage{thmtools} 
\usepackage{hyperref}
\hypersetup{
    colorlinks=true,
    linkcolor=violet,
    filecolor=magenta,      
    urlcolor=cyan,
    citecolor=blue,
    pdffitwindow=true,
}\usepackage[capitalize, nameinlink]{cleveref}

\theoremstyle{plain}
\newtheorem{theorem}{Theorem}[section]

\newtheorem{corollary}[theorem]{Corollary}

\newtheorem{fact}[theorem]{Fact}

\newtheorem{observation}[theorem]{Observation}
\newtheorem{claim}[theorem]{Claim}

\newtheorem{definition}[theorem]{Definition}

\theoremstyle{remark}

\newcommand{\old}[1]{}

\newcommand{\R}{\ensuremath{\mathbb R}}

\newcommand{\E}[1]{{\mathbb{E}}\left[#1\right]}

\def\b1{{\bf 1}}
\def\1{{\bf 1}}

\def\R{\mathbb{R}}

\newcommand{\declareperson}[1]{\expandafter\newcommand\csname#1\endcsname[1]{\textcolor{orange}{#1: ##1}}}

\declareperson{Nathan}
\hypersetup{ colorlinks=true, linkcolor=blue, filecolor=magenta, urlcolor=blue, }

\begin{document}

\title{From Fractional 3-Edge-Connectivity to 2-Edge-Connectivity}
\author{
    Cheng-Hao Fu \\ Boston University
    \and
    Nathan Klein\thanks{The second author was supported by the NSF CAREER grant CCF-2442250.} \\ Boston University
    \and
    Zhuan Khye Koh \\ University of British Columbia
}
\date{}
\maketitle{}

\begin{abstract}
We give an algorithm that produces a 2-edge-connected graph of cost no greater than the cheapest fractionally 3-edge-connected graph. 
As a byproduct of our result, we show that every fractionally 3-edge-connected graph is a convex combination of 2-edge-connected graphs. This proves the first non-trivial case of the conjecture that every fractionally $k$-edge-connected graph is a convex combination of integral $(k-1)$-edge-connected graphs. 
\end{abstract}

\section{Introduction}

Given a graph $G=(V,E)$ with edge costs $c_e \ge 0$ for all $e \in E$, a fundamental problem is to compute the cheapest $k$-edge-connected spanning subgraph. For $k=1$, this is the minimum spanning tree problem. For $k \ge 2$, this problem is $\mathbf{APX}$-hard \cite{Pritchard}, and is known as $k$-ECSS: the $k$-edge-connected spanning subgraph problem. 

For $k\geq 2$, $k$-ECSS has a longstanding 2-approximation due to the work of Frederickson and J\'aJ\'a \cite{FJ81,FJ82}. This approximation ratio remains the state of the art, and beating it is a major open problem for any value of $k\ge 2$. This approximation ratio was also achieved by Jain \cite{Jai01}, whose work introduced the technique of iterative rounding and gave a 2-approximation for the survivable network design problem. Recent work has shown that if one is allowed a small violation in the connectivity for $k$-ECSS, then it is possible to not lose anything in terms of cost. In particular,  Hershkowitz, Klein, and Zenklusen \cite{HKZ24} showed that one can, given a fractionally $k$-edge-connected spanning subgraph, obtain a $(k-10)$-edge-connected solution of no greater cost, and moreover that every fractionally $k$-edge-connected graph can be written as a convex combination of $(k-10)$-edge-connected graphs. 

Kumar and Swamy improved this to achieve  
$(k-2)$-connectivity for even $k$, and $(k-3)$-connectivity for odd values of $k$ \cite{KS25}; similar results were achieved by Nutov \cite{Nutov25} and Nutov and Cohen \cite{NC25}. The main open question in this line of work is whether $(k-1)$-connectivity can be achieved. Here, we resolve this question for $k = 3$ in the affirmative. This is the first non-trivial case, as $k=2$ follows from the fact that a fractionally 2-edge-connected graph dominates a point in the spanning tree polytope.
\begin{restatable}{theorem}{Threetotwo}\label{thm: 3 to 2}
    Given any graph $G=(V,E)$ with edge costs $c \in \R_{\ge 0}^E$, there exists a deterministic polynomial time algorithm that returns a 2-edge-connected integral solution whose cost is at most $c(x)$ for any 3-edge-connected fractional solution $x$.  
\end{restatable}
Recall that $x$ is fractionally $k$-edge-connected if $x(\delta(S)) = \sum_{e \in \delta(S)} x_e \ge k$ for all $\emptyset \neq S \subsetneq V$, and the cost of a fractional solution $x \in [0,1]^E$ is $\sum_{e \in E} c_ex_e$. Using standard techniques, this theorem implies the following, which we believe may have applications elsewhere:
\begin{corollary}
    Let $G=(V,E)$ be fractionally 3-edge-connected with vector $x \in [0,1]^E$. Then, $x$ can be written as a convex combination of spanning 2-edge-connected graphs.    
\end{corollary}
We remark that the above corollary is well known if the output can use each edge more than once. We do not allow edges to be used more than once. 


\subsection{Our Contributions}
Our technique departs from the standard tool used by the three prior works on $k$ to $k-O(1)$ connectivity, iterative relaxation. Instead, we show that an adaptation of Christofides algorithm \cite{Chr76,Ser78} can be used to prove our main theorem. This is a natural starting point, as it can round any fractionally 3-edge-connected graph to an integrally 2-edge-connected \textit{multi}-graph with no greater cost: this is exactly the analysis of Christofides by Wolsey \cite{Wol80} (also see \cite{SW90}). In particular (adapted to our setting), given a fractionally 3-edge-connected point $x$, $\frac{2}{3}x$ dominates a point in the spanning tree polytope and $\frac{1}{3}x$ dominates a point in the $O$-join polytope for any set $O$ with $|O|$ even. Therefore, the MST has cost at most $\frac{2}{3}c(x)$ and the minimum cost $O$-join (where $O$ is the set of odd degree vertices of $T$) has cost at most $\frac{1}{3}c(x)$. 

However, this algorithm produces doubled edges: there is no guarantee that the tree and the join are disjoint. The main contribution of our work is to show how to handle the doubled edges. We design a procedure to replace the doubled edges without reducing connectivity, and bound the cost by a function of the initial solution $x$. At first, this approach looks doomed, as the algorithm has already used its full budget. However, we are then able to show that the cost of the MST is at most $\frac{2}{3}c(x)$ minus the \textit{same} function as our undoubling procedure paid, which completes the proof. We in fact are able to bound the cost of a deterministic algorithm that does not use the LP, which begins with an MST and then adds the minimum cost $O$-join using an adapted cost function. However, our analysis of this algorithm relies on the LP solution. 


To our knowledge, this is a novel way to tackle this family of problems, and we hope that this result can lead to developments towards the solution of the full $k$ to $k-1$ conjecture, or other related questions. As an example, as stated before, achieving an approximation ratio of better than 2 in $k$-ECSS for any $k$ is a major open problem. Our result immediately gives a better than 2 approximation for any 2-ECSS instance where the LP value of each edge is less than or equal to $\frac34-\epsilon$ for any $\epsilon>0$. We believe these techniques may help improve the approximation ratio for 2-ECSS, since the main barrier for a better approximation is how to ensure edges are not used more than once. 

We note that recent work has made progress on special cases of 2-ECSS such as forest augmentation \cite{GrandoniJabalAmeliTraub2022FAP,Hommelsheim2025FAP} as well as matching augmentation and path augmentation \cite{AlimiMomke2026MAP,BamasDrygalaSvensson2022MAP,CheriyanCummingsDippelZhu2023MAP}, where the edge costs are all 0 or 1 and the 0-cost edges form a forest, a set of paths, or a matching.

\subsection{Paper Outline}
After some brief preliminaries in \cref{sec: prelim}, our main theorem is proved in \cref{sec: 3 to 2} by combining results proved in the next two sections. The main analysis is split into two stages. \cref{sec: MST} compares the cost of the MST compared to the cost of the LP. \cref{sec: matching} then analyzes the cost of the $O$-join and undoubling step.

\section{Preliminaries and Notation}\label{sec: prelim}
In the $k$-ECSS problem, we are given a graph $G=(V,E)$ with edge costs $c_e \ge 0$ for all $e \in E$. For a subset of vertices $S\subseteq V$, we will denote the set of edges with exactly one endpoint in $S$ as $\delta(S)$. Given a vector $x \in \R^E$ and a $F \subseteq E$, let $x(F) = \sum_{e \in F} x_e$. 

The $k$-ECSS problem can also be expressed as an integer linear program, which gives the following relaxation. First we define the $k$-ECSS relaxation:
\begin{equation}\label{eq:kecss}
P_{k-\text{ECSS}}
= \left\{x\in[0,1]^E:
x(\delta(S)) \ge k \;
\forall\, \emptyset \neq S \subsetneq V 
\right\}
\end{equation}
Thus the LP is:
\begin{align}
    \min \quad & \sum_{e \in E} c(e) x_e \\
    \text{s.t.}\quad& x \in P_{k-\text{ECSS}}
\end{align}

Seeing as this linear program has a polynomial time separation oracle via standard connectivity and flow algorithms, we can solve this using the ellipsoid method in polynomial time. We note that our algorithm does not depend on an LP solution, and is only used in the analysis. We refer to general \emph{fractional solutions} of $k$-ECSS problems as $x$ such that the connectivity constraints are satisfied, with total cost $c(x)=\sum_{e\in E}c(e)x_e$.

Given an input instance, we will fix a minimum spanning tree $T^*$. 
\begin{definition}[$B_e$]
Given an edge $e\in T^*$, let $(S_e,\overline{S_e})$ be the unique cut for which $\delta(S_e) \cap T^* = \{e\}$. Let $B_e = \delta(S_e)$ be the set of edges in the graph crossing that cut. 
\end{definition}

We define $\phi(e)$ to be the cheapest edge in $B_e$ that is not $e$.
\begin{definition}\label{def: phi}
    $\phi(e)$ for any edge $e\in T^*$ is defined as follows:
    $$\phi(e) := \operatorname*{arg\,min}_{f \in (B_e \smallsetminus \{e\})} c_f$$
    breaking ties arbitrarily so that $\phi(e)$ is a single edge. 
\end{definition}
Recall that our algorithm increases the connectivity of an MST $T^*$ by adding an $O$-join, where $O$ is the set of odd degree vertices in $T^*$. Recall that an $O$-join is a collection of edges with odd degree at every $v \in O$ and even degree at every $v \not\in O$.  
Let $T^* \uplus R$ be the multigraph obtained by taking the multiset union of the edges in $T^*$ and an $O$-join $R$.
We remind the reader that $T^* \uplus R$ is 2-edge-connected. 

\begin{claim}\label{cla: t+m}
Given a spanning tree $T$, if $O$ is the set of odd degree vertices in $T$ and $R$ is an $O$-join, then $G=T\uplus R$ is 2-edge-connected. 
\end{claim}
\begin{proof}
    $T \uplus R$ is Eulerian, so every cut has even parity. It is connected, so every cut has at least two edges. 
\end{proof}

\subsection{Polyhedral Background}

First recall the following description of the dominant of the spanning tree polytope (see, e.g., \cite{Sch03}):
\begin{equation}\label{eq:stpoly}
P^\uparrow_{\text{st}}
= \left\{x\in\R^E_{\ge0}:
\sum_{P \in \mathcal{P}} x(\delta(P)) \ge 2(|\mathcal{P}|-1)
\text{ for every partition } \mathcal{P} \text{ of } V
\right\}
\end{equation}
The following is an immediate consequence, as any fractionally 2-edge-connected $x$ has $$\sum_{P \in \mathcal{P}} x(\delta(P)) \ge 2|\mathcal{P}|.$$ Therefore, it is in $P^\uparrow_{\text{st}}$ and dominates a convex combination of spanning trees. 
\begin{fact}\label{lem: 2ectotree}
Let $x \in P_{2-\text{ECSS}}$. Then there exists a distribution over spanning trees where, for any edge $e$, the probability of using that edge is at most $x_e$.
\end{fact}
Similarly, recall the following description of the dominant of the $O$-join polytope for any $O\subseteq V$, $|O|$ even:
\begin{equation}\label{eq:ojoin}
P^\uparrow_{O-\text{join}}
= \left\{y\in\R^E_{\ge0}:
y(\delta(S)) \ge 1
\forall S \subsetneq V, |S \cap O| \text{ odd} 
\right\}
\end{equation}
The following is immediate from the above description:
\begin{fact}\label{lem: ojoin}
Given any $O \subseteq V$ with $|O|$ even and $y \in P_{1-\text{ECSS}}$, there exists a distribution over $O$-joins where, for any edge $e$, the probability $e$ is used is at most $y_e$. 
\end{fact}
\section{Proof of \cref{thm: 3 to 2}}\label{sec: 3 to 2}
We restate our main result here.

\Threetotwo*
 
This result is contingent on the following two lemmas, both of which will be proved in their respective sections.

\begin{restatable}{lemma}{MSTcost}\label{lem: MSTcost}
Let $x \in P_{3-\text{ECSS}}$ and $c \in \R_{\ge 0}^E$ be a cost vector. Then, the minimum spanning tree $T^*$ has cost at most $c(x) - \sum_{e\in T^*} \frac{c(\phi(e))}{2}$.
\end{restatable}

\begin{restatable}{lemma}{Matchingcost}\label{lem: matchingcost}
Let $c \in \R_{\ge 0}^E$ be a cost vector and $T^*$ an MST. There exists a deterministic polynomial time algorithm that returns an edge set $R\subseteq (E\smallsetminus T^*)$ such that $T^*\cup R$ is 2-edge-connected and $c(R)\leq \frac13 c(x) - \frac13 c(T^*) + \sum_{e\in T^*}\frac{c(\phi(e))}{3}$ for any $x\in P_{3-\text{ECSS}}$.
\end{restatable}

We now show how these lemmas imply the main theorem.
\begin{proof}
Let $T^*$ be an MST and $R$ be the augmentation from \cref{lem: matchingcost}, which we can compute in polynomial time. To bound $c(T^*)+c(R)$, take $\frac{2}{3}$ times the inequality of \cref{lem: MSTcost} plus the inequality given by \cref{lem: matchingcost}. This gives:
$$\frac{2}{3}c(T^*) + c(R) \le c(x)-\frac{1}{3}c(T^*)$$
rearranging gives the theorem.
\end{proof}
As a corollary, we also get the following result, which is standard given the above lemma.
\begin{corollary}
Any $3$-edge-connected fractional solution $x$ on $G$ can be written as a convex combination of $2$-edge-connected integer solutions.
\end{corollary}

\begin{proof}
Suppose for contradiction that $x$ is not in the convex hull of $2$-edge-connected integer solutions. Then, there must be a separating hyperplane $P$ between the point and the polytope. Suppose $c$ is the normal vector to $P$. Then, $c^\top x < c^\top y$ for all of the points $y$ in the polytope. However, we can see from \cref{thm: 3 to 2} that this is impossible. Thus, $x$ must be in the polytope. Note here $c$ may have negative coordinates, however one can simply include all edges with negative costs. 
\end{proof}

We also get the following result which may be of use in approximating 2-ECSS. For example, this demonstrates that if $x_e \le \frac{2}{3}$ for all edges, there is a solution of cost at most $\frac{3}{2}c(x)$. 
\begin{corollary}
Let $x \in P_{2-\text{ECSS}}$, and $x_e\leq \frac34-\epsilon$ for all $e\in E$ and a fixed $0<\epsilon\le \frac{1}{12}$. Then there is a 2-ECSS of cost at most $\frac{1}{\frac12+2\epsilon}c(x) \le (2-6\epsilon)c(x)$.
\end{corollary}
\begin{proof}
It suffices to show that in the vector $x'$ where  $x'_e = \min\{\frac{1}{\frac12+2\epsilon}x_e,1\}$ we have $x'(\delta(S)) \ge 3$ for all $\emptyset \neq S \subsetneq V$. Given this, we can run the algorithm from \cref{thm: 3 to 2} to obtain the corollary.

Consider any cut $S$. Let $r$ be the number of edges $e \in \delta(S)$ that have $x'_e=1$. We must have $r \le 2$, or the cut is already satisfied. Then, using that $x_e \le \frac{3}{4}-\epsilon$, we can bound the remaining mass which is scaled by the full $\frac{1}{\frac{1}{2}+2\epsilon}$, leaving:
$$x'(\delta(S)) \ge r + \frac{1}{\frac{1}{2}+2\epsilon}\left(2-r\left(\frac{3}{4}-\epsilon\right)\right) \ge 3$$
as desired.
\end{proof}
\section{MST Savings}\label{sec: MST}
In this section, we aim to show that the minimum spanning tree of $G$ is cheap enough for our purpose.

\MSTcost*

\subsection{Proof of \cref{lem: MSTcost}}
To do the analysis, we will consider first sampling a random spanning tree $T$ with marginals at most $\frac{2}{3}x$ using \cref{lem: 2ectotree}, and then replacing its edges until it becomes our MST $T^*$. We keep track of the savings of swapping each pair of edges, and in the end aggregate the savings. 

By \cref{lem: 2ectotree}, the expected cost of $T$ is at most $\frac23\sum_{e \in E} c(e) x_e$. Therefore, the following equation holds:

\begin{equation}c(T^*) \leq \frac23\sum_{e \in E} c(e) x_e + \E{c(T^*) - c(T)}.\label{eqn: tree savings}
\end{equation}
We consider the set of edges in $F = T^*\smallsetminus T$. For each edge $e$ in $F$, we insert $e$ into $T$, and remove the most expensive edge $w$ from the resulting cycle. This results in a new tree by matroid exchange. We note that the most expensive edge in any cycle in $G$ will never be in $T^*$ (up to tie-breaking, which we break to consider edges in $T^*$ cheaper), and thus $w$ is not in $T^*$. We say that $e$ \emph{replaces} $w$.

To analyze the savings gained by our replacement, we use the following key observation.

\begin{observation}
For each $e \in F$ replacing $w$ in the above fashion, $c(w)\geq c(\phi(e))$.
\end{observation}

Clearly, if $w$ is in $B_{e}$, we are done by definition. If not, then $w$ must be on one side of the cut. However, it is in a cycle with $e$. This means that there must be some edge not equal to $e$ in the cycle that crosses the cut, and therefore some edge in $B_{e}$. Since $w$ has been selected, it is at least as expensive as that edge, and so it is at least as expensive as $\phi(e)$.

Thus, we can lower bound the amount the cost of $T$ decreases in each step by $c(\phi(e)) - c(e)$, and the total savings of going from $T$ to $T^*$ as being at least $\sum_{e\in F} (c(\phi(e))-c(e))$. This is a bound on the value of $c(T)-c(T^*)$ for any particular selection of spanning tree $T$.

$$c(T) - c(T^*) \ge \sum_{e\in F} (c(\phi(e))-c(e))$$

In order to calculate the expectation of this value, we note that the savings brought by any edge $e$ in $T^*$ is applied every time $e$ is not included in $T$. Since we know that $T$ is drawn from a distribution that will only use any edge at most $\frac23$ of the time (as we scaled $x$ by $\frac{2}{3}$ and $x_e \le 1$) we know that $e$ will not be included in $T$ at least $\frac13$ of the time. Thus, the expected savings from each $e$ over the distribution is at least $\frac{c(\phi(e))-c(e)}3$, noting this is non-negative by the optimality of $T^*$. By linearity of expectation:

\begin{equation}
    \E{c(T) - c(T^*)}\geq \sum_{e\in T^*} \frac{c(\phi(e))-c(e)}{3}.
\end{equation}

We can now flip the sign and insert into \eqref{eqn: tree savings} to get

$$c(T^*) \leq \frac23\sum_{e \in E} c(e) x_e + \E{c(T^*) - c(T)}\leq \frac23\sum_{e \in E} c(e) x_e -\sum_{e\in T^*} \frac{c(\phi(e))-c(e)}{3}.$$

Noting that $c(T^*) = \sum_{e\in T^*}c(e)$, we can simplify this to:

\begin{align*}
    c(T^*)&\leq\frac23\sum_{e \in E} c(e) x_e -\sum_{e\in T^*} \frac{c(\phi(e))}{3} + \frac13c(T^*)\\
    \frac23 c(T^*)&\leq\frac23\sum_{e \in E} c(e) x_e -\sum_{e\in T^*} \frac{c(\phi(e))}{3}\\
    c(T^*)&\leq\sum_{e \in E} c(e) x_e - \sum_{e\in T^*} \frac{c(\phi(e))}{2}.
\end{align*}

\section{Adding the $O$-Join}\label{sec: matching}
In this section, we will show that we can cheaply augment the MST into a 2-edge-connected graph.

\Matchingcost*

This proof will be divided into two sections. The first will present the deterministic algorithm, and the second will justify its cost.

\subsection{The Algorithm}

Before we present the algorithm, let us first entertain a simple (flawed) algorithm. Let $R$ be the min-cost $O$-join where $O$ is the set of odd degree vertices of $T^*$ (we can compute $R$ in polynomial time by \cite{EJ73}). This algorithm returns a 2-edge-connected graph by \cref{cla: t+m}. The only flaw with this algorithm is that $R$ could reuse some edges of $T^*$, causing $T^* \uplus R$ to have a doubled edges.

However, not all hope is lost. Whenever $T^*$ and $R$ use the same edge $e$, we can try to delete one copy of it, while replacing it with another, potentially more expensive, edge to maintain 2-edge-connectivity. Note we do not need to maintain that the augmentation is an $O$-join, only that the graph is 2-edge-connected. This is crucial to our analysis. To get a handle on the cost of this operation, we make a simple observation.



\begin{observation}
    If a doubled edge $e$ is a bridge after a copy of it has been deleted, there is only one cut where $e$ is the bridge. That is, $e$ is only in a cut of connectivity 2 for one cut in $T^*\uplus R$.
\end{observation}
This follows from the fact that the cut $(S_e, \overline S_e)$ with $\delta(S_e)\cap T^* = \{e\}$ is unique, 
and, in fact, the bridge cut is the same as the cut in question.  So, if we delete a copy of $e$ and include any other edge in this unique cut, we preserve 2-edge-connectivity. We thus get the following.


\begin{observation}\label{obs: bridgedouble}
Let $e$ be a doubled edge so that after removing a copy of $e$, it is a bridge. Then, one copy of $e$ can be replaced with $\phi(e)$ while preserving 2-edge-connectivity.
\end{observation}

By \cref{obs: bridgedouble}, whenever $T^*$ and $R$ use the same edge $e$, it can be repaired with cost at most $c(\phi(e))-c(e)$. Thus, if we want to minimize the cost of a join, we should think of the true cost of taking $e$ in our $O$-join as $c(\phi(e))$, rather than $c(e)$. It turns out that this is good enough. Now to find a min-cost join, rather than passing along the original $G$ with $c$, we pass along $G$ with $c'$, where we modify the cost of every MST edge $e$ to be $c(\phi(e))$ instead. We now present the entire algorithm in full.

\begin{algorithm}[H]
\caption{Tree Augmentation}
\label{alg:o-join-modification}

\KwIn{Graph $G=(V,E)$, edge costs $c$,  MST $T^*$}
\KwOut{2-EC $H$}

$O\gets$ Odd degree vertices in $T^*$

$c' \gets c$

\For{$e\in T^*$}{
    
    $c'(e)\gets c(\phi(e))$
}

$R\gets$ Min-cost $O$\text{-join} using $c'$.

\For{$e\in T^*\cap R$}{
    $R \gets (R\smallsetminus\{e\}) \cup \{\phi(e)\}$
}
\Return $H = T^*\cup R$\;
\end{algorithm}

The above observations show that $H$ is 2-edge-connected. All that remains is to show that this algorithm returns a cheap enough solution.

\subsection{Proof of \Cref{lem: matchingcost}}
To analyze the cost of \cref{alg:o-join-modification}, we argue that it costs no more than the expectation of a randomized process, which we will outline here in \cref{alg:random-o-join-modification}. We note that, given $x \in P_{3-\text{ECSS}}$, taking $\frac13x$ yields a 1-ECSS fractional solution. This allows us to invoke \cref{lem: ojoin} from the literature to give a distribution $\mu$ over $O$-joins of the odd degree vertices of $T^*$ so that for any edge $e$, the probability of using each edge in the join is at most $\frac13 x$. 

\begin{algorithm}[H]
\caption{Randomized Tree Augmentation}
\label{alg:random-o-join-modification}

\KwIn{Graph $G=(V,E)$, edge costs $c$, MST $T^*$, $x \in P_{3-\text{ECSS}}$}
\KwOut{2-EC $H$}

$O\gets$ Odd degree vertices in $T^*$

$\mu \gets$ Distribution of $O$-joins with marginals at most $x/3$

$R \sim \mu$

\For{$e\in T^*\cap R$}{
    $R \gets (R\smallsetminus\{e\}) \uplus \{\phi(e)\}$
}

\Return $H = T^*\cup R$\;
\end{algorithm}

Basically, \cref{alg:random-o-join-modification} randomly selects an $O$-join from the distribution $\mu$ rather than deterministically computing one using the modified cost $c'$, and, instead of a union when modifying $R$, it uses a multiset union. This detail allows the final output to be a multigraph that is not an ECSS solution, but since it's only used to help us analyze the cost, which we will see in the following claim, it is not a problem.

\begin{claim}\label{cla:alg comparison}
For any draw $R$ from the distribution $\mu$ in \cref{alg:random-o-join-modification}, the cost of the augmentation $(R_2)$
is at least that of the one outputted in \cref{alg:o-join-modification} $(R_1)$. Therefore, the expected cost of $R_2$ is at least the cost of $R_1$.
\end{claim}
\begin{proof}
After drawing an $O$-join $R$ from $\mu$ in \cref{alg:random-o-join-modification}, we see that the augmentation $R_2$ at the end of the algorithm is obtained from $R$ by replacing each edge $e\in T^*\cap R$ with a copy of $\phi(e)$. This means that we pay $c(\phi(e))$ for every edge in $T^*$, rather than $c(e)$. This is exactly what the $O$-join from \cref{alg:o-join-modification} is doing, only that it finds the minimum $O$-join subject to this cost, not a random one. Furthermore, \cref{alg:o-join-modification} reduces the cost whenever the same edge is chosen multiple times, whereas \cref{alg:random-o-join-modification} does not.
\end{proof}

Thus, we only need to bound the cost of $R_2$ in expectation.  First, what is the expected cost of a join $R$ drawn from $\mu$?  By \cref{lem: ojoin}, this is at most $\frac13c(x)$. Now, consider the modifications made to $R$ to obtain $R_2$. For each $e$ that is in both $T^*$ and $R$, we pay $c(\phi(e))$ rather than $c(e)$. In other words, whenever we replace an edge, the cost goes up by $c(\phi(e)) - c(e)$. So, the cost of $R_2$ is

$$c(R_2) = c(R) + \sum_{e\in T^*\cap R} (c(\phi(e)) - c(e)).$$

Next, we look at the probability that any particular edge is in $T^*\cap R$. Since we drew $R$ from a distribution that has LP weight at most $\frac13$ on each edge, we know that a particular tree edge appears in the join with probability at most $\frac 13$. Hence, the expected cost of $R_2$ is at most

$$\E{c(R_2)} = \E{c(R)} + \E{\sum_{e\in T^*\cap R} (c(\phi(e)) - c(e))}\leq \frac13 c(x) + \frac13\sum_{e\in T^*} (c(\phi(e)) - c(e))$$

Noting again that $c(T^*) = \sum_{e\in T^*}c(e)$ completes the proof.

\section*{AI Usage}

AI was not used in any way to produce the proof given here, or to produce the exposition. OpenAI's Astra model was used to check this document for errors and for typesetting.  

\printbibliography

\end{document}